\documentclass[12pt,letterpaper]{article}
 
\usepackage[margin=1.03in,top=0.9in,bottom=0.93in]{geometry}
\usepackage{amsmath,amssymb,amsthm,booktabs,graphicx,placeins}
\usepackage[round,authoryear]{natbib}
\usepackage[hidelinks]{hyperref}
\usepackage{fancyhdr}
\numberwithin{equation}{section}
\newtheorem{theorem}{Theorem}[section]
\newtheorem{lemma}[theorem]{Lemma}
\newtheorem{corollary}[theorem]{Corollary}
\newtheorem{proposition}[theorem]{Proposition}
\newtheorem{remark}[theorem]{Remark}
\newtheorem{example}[theorem]{Example}

\newcommand{\T}{\mathsf T}
\newcommand{\B}[1]{\boldsymbol{#1}}
\DeclareMathOperator{\tr}{tr}

\newcommand{\F}{\mathbf F}
\newcommand{\K}{\mathbf K}
\newcommand{\M}{\mathbf M}
\newcommand{\A}{\mathbf A}
\newcommand{\I}{\mathbf I}
\newcommand{\f}{\mathbf f}
\newcommand{\x}{\mathbf x}
\newcommand{\bb}{\mathbf b}
\allowdisplaybreaks[1]
\hypersetup{pdftitle={Optimal treatment allocation in clinical trials with
two time-to-event endpoints under type~I censoring}}

\title{Optimal treatment allocation in clinical trials with
two time-to-event endpoints under type~I censoring}
 
\author{
Osama Idais$^{1}$\thanks{Corresponding author.
Email: \texttt{osamaidais@gmail.com}}
\qquad
Eric Nyarko$^{2}$\thanks{Email: \texttt{ericnyarko@ug.edu.gh}}
\\[1.2ex]
\small $^{1}$Independent Researcher, Mannheim, Germany
\\[0.6ex]
\small $^{2}$Department of Statistics and Actuarial Science,\\
\small School of Physical and Mathematical Sciences,\\
\small University of Ghana, Box LG 115, Legon, Accra, Ghana
}

\date{}
\begin{document}
\maketitle
\vspace{-2.6em}
\begin{abstract}
In many clinical trials, particularly in cardiovascular research,
two time-to-event endpoints are of primary interest and are
analyzed either separately or as a composite endpoint.
However, the development of optimal designs for trials in which
these endpoints are jointly modeled has received limited attention.
In this paper, we derive locally $D$-optimal designs for the
Block--Basu bivariate exponential regression model under
type~I censoring. We obtain explicit expressions for the intensity
matrix and the corresponding Fisher information matrix.
We first consider a single treatment factor, starting with
two treatment arms and subsequently extending the design
region to a finite set of doses and a continuous dose interval.
We then investigate models with two treatment factors defined
on discrete and continuous design regions.
The results are generalized to the optimal allocation of
patients on an arbitrary fixed saturated support.
We establish bounds on the optimal allocation proportions
and the $D$-efficiency of equal allocation that are independent
of the nominal parameter values.
The methodology is illustrated using the dose levels of
the SOCRATES-REDUCED trial and the treatment combinations
of the AUGUSTUS trial.
\end{abstract}


\section{Introduction}

In cardiovascular research, the efficacy and safety of a treatment
are frequently assessed through several time-to-event endpoints.
Examples include the time to cardiovascular death, myocardial
infarction, hospitalization for heart failure and major bleeding.
In trials evaluating antithrombotic therapies, particular interest
lies in the prevention of cardiovascular events and the associated
risk of bleeding. For instance, the AUGUSTUS trial investigated
the effects of different antithrombotic regimens on bleeding,
hospitalization and ischemic events in patients with atrial
fibrillation \citep{lopes2019}. Similarly, the POPular TAVI trial
compared antiplatelet therapies with respect to bleeding and
thromboembolic events following transcatheter aortic valve
implantation \citep{brouwer2020}.

A common approach in cardiovascular trials is to combine several
clinically relevant endpoints into a composite endpoint and
consider the time to the first occurrence of any of its
components \citep{rauch2018}. For two event times $T_1$ and $T_2$,
this approach reduces the outcome to the univariate random
variable $T=\min(T_1,T_2)$. Although the resulting analysis
facilitates the assessment of an overall treatment effect,
information on the subsequent occurrence of the remaining event
is no longer used in the analysis of the composite endpoint.

Consider, for example, a clinical trial in which patients
are followed from hospital discharge until the end of a
prespecified follow-up period. Let $T_1$ denote the time
to first rehospitalization for worsening heart failure
and $T_2$ the time to first nonfatal major bleeding.
Either event may occur first, and the occurrence of one
event does not necessarily preclude the occurrence of
the other. When follow-up continues after the first event,
both event times may be observed in the same patient.
This motivates the use of a bivariate lifetime distribution
to study the treatment effects on both event times while
accounting for their dependence.

Censoring is an inherent feature of many clinical trials, since
the duration of follow-up is usually specified in advance.
At the end of follow-up, both events, only one of them, or
neither event may have been observed. Under type~I censoring,
the contribution of a patient to the likelihood therefore
depends on the observed event times and the corresponding
censoring indicators. As the probabilities of these observation
patterns may vary across treatment groups, the amount of
information available for parameter estimation depends on both
the treatment allocation and the duration of follow-up.

This raises an important question at the planning stage of a
clinical trial. How should patients be allocated to the available
treatment groups to estimate the parameters of a bivariate
lifetime model as precisely as possible? In dose-finding trials,
an additional question concerns the selection of the dose levels
at which patients should be observed.

In this paper, we consider the absolutely continuous bivariate
exponential distribution introduced by \citet{block1974}.
The model accommodates both possible event orders and provides
a convenient representation in terms of the waiting time to the
first event, the identity of that event and the subsequent
waiting time to the remaining event. Statistical inference for
this distribution under censoring has been investigated by
several authors. \citet{hanagal1992} considered estimation from
time-censored bivariate exponential samples, whereas
\citet{dosSantos2011} developed a Bayesian regression approach
in the presence of covariates and right-censored observations.
\citet[Chapter~4]{pi2012} derived the Fisher information matrix
for the Block--Basu distribution under type~II censoring.

Optimal experimental designs for censored survival data have
received considerable attention in the statistical literature.
\citet{konstantinou2014} derived locally optimal designs for
nonlinear regression models with applications to censored
survival data. \citet{taylor2024} investigated Bayesian
$D$-optimal designs for censored life tests.
More recently, \citet{zhou2026} developed optimal designs
for discrete-time survival models with competing risks,
where interest lies in the time to the first event and
its type. In the present paper, we consider two dependent
event times, both of which may be observed in the same
patient and the time elapsed between the first
and second events provides additional information for
parameter estimation. 

Optimal designs for dependent responses have also been studied
by \citet{perrone2016} within the framework of copula models.
Related allocation problems arise in the construction of
optimal designs for dose--response models with shared parameters
\citep{feller2017,liu2026}. The design problem considered here
combines dependent event times, treatment-specific regression
effects and administrative censoring. In particular, the
information available from observing the second event depends
on the occurrence and timing of the first event.

In this paper, we develop a methodology for constructing
locally $D$-optimal designs for the Block--Basu bivariate
exponential regression model under type~I censoring.
We derive the Fisher information matrix and investigate
the optimal allocation of patients across treatment groups,
with particular attention to minimally supported designs
and the efficiency of equal allocation. We consider two-arm
trials, dose-finding trials and factorial trials. The
methodology is illustrated using the dose levels of the
SOCRATES-REDUCED trial and the treatment combinations of
the AUGUSTUS trial.

The paper is structured as follows.
Section~\ref{sec:model} introduces the bivariate exponential
regression model, describes the censoring mechanism and
derives the Fisher information matrix.
Section~\ref{sec:num} presents numerically computed locally
$D$-optimal designs for different treatment settings.
Section~\ref{sec:theory} provides an analytical characterization
of the optimal designs, including the allocation of patients
between two treatments, over a finite dose region and on a
fixed saturated support.
Section~\ref{ord:model} concludes the paper with a discussion
of the results and directions for further research.
Mathematical proofs are provided in the Appendix.

\section{Model specification and design framework}\label{sec:model}

\subsection{The probability model}

Measure both times from the same clinical origin. For one patient, let $T_1$ and $T_2$ be the times to the first occurrences of endpoints 1 and 2, respectively. Patients are independent. The treatment or dose setting is $\x$ and its regressor vector is $\f=\f(\x)$, with $p$ components including an intercept. The two endpoint-specific rates $\lambda_1,\lambda_2$ may vary with $\x$. A third positive rate $\lambda_{3}$ is common to all settings. Following the regression specification of \citet{dosSantos2011}, let
\begin{equation}\label{eq:model}
 \log\lambda_j(\x)=\f(\x)^\T\B\beta_j,\quad j=1,2,
 \qquad \log\lambda_{3}=\beta_3 .
\end{equation}
The full parameter vector is $\B\beta=(\B\beta_1^\T,\B\beta_2^\T,\beta_3)^\T$. It has $d=2p+1$ entries. Each rate has units of inverse time. The three rates are parameters of the joint model. In particular, $\lambda_j$ alone is not the marginal hazard of endpoint $j$.
At a fixed setting, write $\lambda_{12}=\lambda_1+\lambda_2$,
$\lambda=\lambda_{12}+\lambda_3$, and $\pi_j=\lambda_j/\lambda_{12}$
for $j=1,2$. Let $\lambda_{13}=\lambda_1+\lambda_3$ and
$\lambda_{23}=\lambda_2+\lambda_3$. Suppose endpoint $j$ occurs first
and endpoint $k$ occurs second, so that $0<t_j<t_k$, where
$(j,k)=(1,2)$ or $(2,1)$. The factor $\lambda e^{-\lambda t_j}$ is the density of the first
event time, and $\pi_j$ is the probability that endpoint $j$ occurs
first. Given that endpoint $j$ occurs first at time $t_j$, the factor
$\lambda_{k3}e^{-\lambda_{k3}(t_k-t_j)}$ is the conditional density
of the waiting time from event $j$ to event $k$, evaluated at the
observed gap $t_k-t_j$.  For $0<t_j<t_k$, where $(j,k)=(1,2)$ or $(2,1)$, we have
$\lambda_j+\lambda_{k3}=\lambda$. Thus the Block--Basu density
can be written as
\begin{equation}\label{eq:density}
\begin{aligned}
 f_T(t_1,t_2)
 &= \frac{\lambda}{\lambda_{12}}\lambda_j\lambda_{k3}
    \exp(-\lambda_j t_j-\lambda_{k3}t_k)\\
 &= \lambda e^{-\lambda t_j}\,
    \pi_j\,
    \lambda_{k3}e^{-\lambda_{k3}(t_k-t_j)}.
\end{aligned}
\end{equation}
For each fixed $t_j>0$, the last factor $\lambda_{k3}e^{-\lambda_{k3}(t_k-t_j)}$ integrates to one over
$t_k>t_j$. Integrating the remaining expression over $t_j>0$ gives
\[
 \Pr(T_j<T_k)
 = \pi_j\int_0^\infty \lambda e^{-\lambda t_j}\,dt_j
 = \pi_j.
\]
Conditioning on $T_j<T_k$ therefore divides the density in
\eqref{eq:density} by $\pi_j$. The first factor is the exponential
density of $T_j$ with rate $\lambda$. The last factor is the
exponential density of the gap $T_k-T_j$ with rate $\lambda_{k3}$.
Since this gap distribution is the same for every first event time
$t_j$, the gap $T_k-T_j$ and the first event time $T_j$ are
independent conditional on $T_j<T_k$.

For example, if endpoint~1 is rehospitalization and endpoint~2 is
bleeding, the probability that rehospitalization occurs first is
$\lambda_1/\lambda_{12}$. Among patients who are rehospitalized
first, the mean time from rehospitalization to bleeding is
$1/\lambda_{23}$.

\subsection{Type I right censoring and likelihood}
For endpoint $j=1,2$, let $c_j>0$ denote the follow-up duration
specified in the study protocol, measured from hospital discharge.
We observe $Y_j=\min(T_j,c_j)$ and $\Delta_j=\mathbf{1}\{T_j\le c_j\}$.
If $\Delta_j=1$, the event time is recorded. If $\Delta_j=0$, event $j$ has not occurred by the end of follow-up
at $c_j$, which means the event time is right-censored at $c_j$. This is type~I right censoring
\citep[Ch.~1]{kalbfleisch}. We therefore observe $Y_j=c_j$ and know only that $T_j>c_j$.  For example, suppose the protocol records the first rehospitalization for heart failure through day $c_1=90$
and the first major bleed through day $c_2=30$. For a patient first
rehospitalized on day~60 with no major bleed by day~30, the observed
data are $(Y_1,\Delta_1)=(60,1)$ and $(Y_2,\Delta_2)=(30,0)$.
The event order is unknown because a bleed could have occurred
between days~30 and~60.

When both event times are right-censored, the patient's record tells
us that $T_1>c_1$ and $T_2>c_2$. The probability of this observation
is $S(c_1,c_2)$, where
\[
 S(t_1,t_2)=\Pr(T_1>t_1,T_2>t_2), \qquad t_1,t_2\ge 0,
\]
is the joint survivor function.

 To derive $S(t_1,t_2)$, first suppose $t_1\le t_2$. If both events
occur after $t_2$, then the first event time exceeds $t_2$, so
\[
 S(t_2,t_2)=e^{-\lambda t_2}.
\]
It remains to account for patients who experience event~1 between
$t_1$ and $t_2$ and remain free of event~2 through $t_2$.
From \eqref{eq:density}, the density of event~1 occurring first
at $t_1$ is $\pi_1\lambda e^{-\lambda t_1}$. Given that event~1
occurs first at $t_1$, the probability that event~2 occurs after
$t_2$ is $e^{-\lambda_{23}(t_2-t_1)}$. Thus, for $t_1<t_2$,
\[
 -\frac{\partial S(t_1,t_2)}{\partial t_1}
 =\pi_1\lambda e^{-\lambda t_1}e^{-\lambda_{23}(t_2-t_1)}
 =\pi_1\lambda e^{-\lambda_{23}t_2}e^{-\lambda_1t_1},
\]
where $\lambda-\lambda_{23}=\lambda_1$. Holding $t_2$ fixed and
integrating this expression between $t_1$ and $t_2$ gives
\[
 S(t_1,t_2)-S(t_2,t_2)
 =\frac{\pi_1\lambda}{\lambda_1}e^{-\lambda_{23}t_2}
   \bigl(e^{-\lambda_1t_1}-e^{-\lambda_1t_2}\bigr).
\]
Substituting $S(t_2,t_2)=e^{-\lambda t_2}$ and
$\pi_1=\lambda_1/\lambda_{12}$ yields
\[
 S(t_1,t_2)
 =\frac{\lambda}{\lambda_{12}}
    e^{-\lambda_1t_1-\lambda_{23}t_2}
  -\frac{\lambda_3}{\lambda_{12}}e^{-\lambda t_2}.
\]
Exchanging the labels gives the case $t_2<t_1$. Combining the two cases,
\begin{equation}\label{eq:surv}
\begin{aligned}
 S(t_1,t_2)
 &=\frac{\lambda}{\lambda_{12}}
   \exp\{-\lambda_1t_1-\lambda_2t_2-\lambda_3\max(t_1,t_2)\}\\
 &\quad-\frac{\lambda_3}{\lambda_{12}}
              \exp\{-\lambda\max(t_1,t_2)\}.
\end{aligned}
\end{equation}

Since both event times are positive, $\Pr(T_1>t)=S(t,0)$ and
$\Pr(T_2>t)=S(0,t)$. Substituting into \eqref{eq:surv} gives
the marginal survivor function for each endpoint,
\[
 \Pr(T_j>t)
 =\frac{\lambda e^{-\lambda_{j3}t}-\lambda_3e^{-\lambda t}}
        {\lambda_{12}},
 \qquad t\ge 0,\quad j=1,2.
\]

Each patient's likelihood contribution depends on which event times
are observed. Let $g_{ab}$ denote this contribution when
$(\Delta_1,\Delta_2)=(a,b)$. For example, $g_{10}$ applies when
event~1 is observed and the time to event~2 is right-censored at
$c_2$. Table~\ref{tab:patterns} gives the likelihood contributions
for all four observation patterns \citep{dosSantos2011}.
For observed indicators $(a,b)$, write $g_{ab}$ for a single patient's likelihood contribution. The four possibilities are given in Table~\ref{tab:patterns} \citep{dosSantos2011}.

\begin{table}[htbp]\centering
\caption{The contribution of each observed outcome. A partial derivative acts on the indicated time argument.}\label{tab:patterns}
\begin{tabular}{cll}\toprule
$(a,b)$ & Clinical observation & Likelihood contribution \\ \midrule
$(1,1)$ & Both times recorded & $g_{11}=f_T(y_1,y_2)$\\
$(1,0)$ & Only event 1 recorded & $g_{10}=-\partial_1 S(y_1,c_2)$\\
$(0,1)$ & Only event 2 recorded & $g_{01}=-\partial_2 S(c_1,y_2)$\\
$(0,0)$ & Both times exceed their cutoffs & $g_{00}=S(c_1,c_2)$\\ \bottomrule
\end{tabular}
\end{table}
For instance, when $(\Delta_1,\Delta_2)=(1,0)$, we observe event~1
at time $y_1$ and know only that $T_2>c_2$. The patient's likelihood
contribution is therefore
\[
 g_{10}(y_1,c_2)=\int_{c_2}^{\infty} f_T(y_1,t_2)\,dt_2.
\]
If $y_1\le c_2$, event~1 necessarily occurred first. If $c_2<y_1$,
both orders are possible. Splitting the integral at $y_1$ shows
how each order contributes:
\[
 g_{10}(y_1,c_2)
 =\underbrace{\int_{c_2}^{y_1} f_T(y_1,t_2)\,dt_2}
             _{\text{event~2 occurs first}}
 +\underbrace{\int_{y_1}^{\infty} f_T(y_1,t_2)\,dt_2}
             _{\text{event~1 occurs first}}.
\]
For independent patients, the full likelihood is the product of
their individual contributions from Table~\ref{tab:patterns}.

Write $\B\eta=(\log\lambda_1,\log\lambda_2,\log\lambda_{3})^\T$. The score $\mathbf s_{ab}=\partial\log g_{ab}/\partial\B\eta$ is a column of three derivatives. Its expected outer product gives the Fisher information for the three log-rates. We call this the \emph{intensity matrix}, denoted by $\K(\x)$. For general fixed cutoffs its expression is
\begin{align}
\K(\x)={}&\int_0^{c_1}\!\int_0^{c_2}\mathbf s_{11}\mathbf s_{11}^\T
                  g_{11}(y_1,y_2)\,dy_2\,dy_1 \notag\\
 &+\int_0^{c_1}\mathbf s_{10}\mathbf s_{10}^\T g_{10}(y_1,c_2)\,dy_1
 +\int_0^{c_2}\mathbf s_{01}\mathbf s_{01}^\T g_{01}(c_1,y_2)\,dy_2
 +\mathbf s_{00}\mathbf s_{00}^\T g_{00}(c_1,c_2).\label{eq:general}
\end{align}
Each score is evaluated at the same arguments as its likelihood contribution. The last term is a point mass. The other three terms integrate over the times that are actually observed.

\subsection{Intensity matrix under common follow-up}\label{sec:intensity}

Suppose both endpoints have the same follow-up limit, $c_1=c_2=\tau$.
The probability of observing at least one event by $\tau$ is
$Q=1-e^{-\lambda\tau}$. For $(j,k)=(1,2)$ or $(2,1)$, let
\[
 H_j=\Pr(T_k\le\tau\mid T_j<T_k)
\]
denote the probability of observing both events by $\tau$, given that
endpoint $j$ occurs first. If the first event occurs at time
$t_j<\tau$, the remaining follow-up time is $\tau-t_j$. From
\eqref{eq:density}, the gap $T_k-T_j$ has exponential rate
$\lambda_{k3}$ and is independent of $T_j$ conditional on $T_j<T_k$.
Integrating over the possible first event times gives
\begin{align}
 H_j
 &=\int_0^\tau \lambda e^{-\lambda t_j}
     \bigl\{1-e^{-\lambda_{k3}(\tau-t_j)}\bigr\}\,dt_j \notag\\
 &=1-e^{-\lambda\tau}
   -\lambda e^{-\lambda_{k3}\tau}
      \int_0^\tau e^{-\lambda_j t_j}\,dt_j \notag\\
 &=1-e^{-\lambda\tau}
   -\frac{\lambda}{\lambda_j}e^{-\lambda_{k3}\tau}
      \bigl(1-e^{-\lambda_j\tau}\bigr) \notag\\
 &=1-\frac{\lambda e^{-\lambda_{k3}\tau}
            -\lambda_{k3}e^{-\lambda\tau}}{\lambda_j},
 \label{eq:H}
\end{align}
where $\lambda=\lambda_j+\lambda_{k3}$.

The probability of observing both events in the order $j,k$ is
$\pi_jH_j$. Since $\pi_jQ$ is the probability of observing event $j$
first by $\tau$, the probability of observing only event $j$ is
$\pi_jQ-\pi_jH_j=\pi_j(Q-H_j)$. The probability of observing
neither event is $1-Q=e^{-\lambda\tau}$. Under complete observation
($\tau=\infty$), $Q=H_1=H_2=1$.

If only event $j$ is observed at time $y_j<\tau$, the gap to
event $k$ must exceed $\tau-y_j$. The patient's likelihood
contribution is therefore
\[
 \pi_j\lambda e^{-\lambda y_j}
       e^{-\lambda_{k3}(\tau-y_j)}
 =\lambda\pi_j e^{-\lambda_j y_j-\lambda_{k3}\tau}.
\]
Thus, under common follow-up, the three censored contributions in
Table~\ref{tab:patterns} are
\[
\begin{aligned}
 g_{10}(y_1,\tau)
   &=\lambda\pi_1 e^{-\lambda_1y_1-\lambda_{23}\tau},\\
 g_{01}(\tau,y_2)
   &=\lambda\pi_2 e^{-\lambda_2y_2-\lambda_{13}\tau},\\
 g_{00}(\tau,\tau)
   &=e^{-\lambda\tau}.
\end{aligned}
\]
\begin{lemma}\label{lem:intensity}
Suppose $\lambda_1,\lambda_2,\lambda_3>0$ and $0<\tau\le\infty$.
The intensity matrix $\K=(q_{ij})_{i,j=1}^3$ for the three log-rates
is symmetric and positive definite. For $(j,k)=(1,2)$ or $(2,1)$,
its entries are
\begin{equation}\label{eq:entries}
\begin{aligned}
 q_{j3}
 &=\lambda_j\lambda_3
   \left(\frac{Q}{\lambda^2}
        +\frac{\pi_k H_k}{\lambda_{j3}^2}\right),\\
 q_{jj}
 &=\frac{\lambda_j}{\lambda_3}q_{j3}+Q\pi_1\pi_2,\\
 q_{12}
 &=\frac{Q\lambda_1\lambda_2}{\lambda^2}-Q\pi_1\pi_2,\\
 q_{33}
 &=\lambda_3^2
   \left(\frac{Q}{\lambda^2}
        +\frac{\pi_1 H_1}{\lambda_{23}^2}
        +\frac{\pi_2 H_2}{\lambda_{13}^2}\right).
\end{aligned}
\end{equation}
\end{lemma}
\begin{proof}
The proof is given in Appendix~\ref{app:intensity}.
\end{proof}

\subsection{Fisher information}

For a single-response generalized linear model, a single linear predictor $\eta=\f^\T\B\beta$ gives the point information $q(\eta)\f\f^\T$. The scalar $q=(d\mu/d\eta)^2/\operatorname{Var}(Y)$ is called the intensity function. Here there are three predictors. Their three score variances and three cross-covariances form the matrix $\K$. To transfer that information to the regression coefficients, use the $3\times d$ design matrix
\[
 \F(\x)=\frac{\partial\B\eta}{\partial\B\beta^\T}
 =\begin{pmatrix}\f^\T&\mathbf0^\T&0\\\mathbf0^\T&\f^\T&0\\
 \mathbf0^\T&\mathbf0^\T&1\end{pmatrix}.
\]
The coefficient score is $\F^\T\mathbf s$. Taking its expected outer product gives the per-patient Fisher information explicitly,
\begin{equation}\label{eq:I}
 \I(\x)=\F^\T\K\F=
 \begin{pmatrix}
 q_{11}\f\f^\T&q_{12}\f\f^\T&q_{13}\f\\
 q_{12}\f\f^\T&q_{22}\f\f^\T&q_{23}\f\\
 q_{13}\f^\T&q_{23}\f^\T&q_{33}
 \end{pmatrix}.
\end{equation}
The two diagonal regression blocks have dimension $p\times p$. The final entry concerns the common log-rate. Equations~\eqref{eq:entries} and \eqref{eq:I} are the matrix counterpart of the usual GLM intensity formula.

A design region $\mathcal X$ is the set of allowable settings. An approximate design $\xi$ specifies settings $\x_i$ (its support) and fractions $w_i>0$ of patients allocated there, with $\sum_iw_i=1$. At a chosen planning value of $\B\beta$, its information per patient and for $n$ independent patients with $n w_i$ patients at each setting are, respectively,
\begin{equation}\label{eq:M}
 \M(\xi)=\sum_i w_i\I(\x_i),\qquad \I_n=n\M(\xi).
\end{equation}
 
Under common follow-up, Lemma~\ref{lem:intensity} ensures
that $\K(\x)$ is positive definite for all $\x\in\mathcal X$.
 Hence the design information matrix, $\M(\xi)$ is nonsingular if and only if
the regressor vectors $\f(\x_i)$ at the support points
of $\xi$ span $\mathbb R^p$.

For a given nominal value of $\B\beta$, a design $\xi^*$
is called locally $D$-optimal if it maximizes
$\log\det\M(\xi,\B\beta)$ over all designs on $\mathcal X$.
Equivalently, for a fixed sample size and confidence level,
$\xi^*$ minimizes the volume of the asymptotic confidence
ellipsoid for $\B\beta$ \citep{pukelsheim2006}.

To assess whether assigning more patients to $\x$ improves the design,
allocate a fraction $1-\varepsilon$ according to $\xi$ and a fraction
$\varepsilon$ to $\x$. The rate of change in the log determinant at
$\varepsilon=0$ is
\begin{align}
 \left.\frac{d}{d\varepsilon}
 \log\det\bigl\{(1-\varepsilon)\M(\xi)+\varepsilon\I(\x)\bigr\}
 \right|_{\varepsilon=0^+}
 &=\tr\bigl\{\M(\xi)^{-1}(\I(\x)-\M(\xi))\bigr\}\notag\\
 &=\psi(\x,\xi)-d,
 \qquad
 \psi(\x,\xi)=\tr\bigl\{\M(\xi)^{-1}\I(\x)\bigr\}.
 \label{eq:get}
\end{align}
Thus, if $\psi(\x,\xi)>d$, assigning a sufficiently small additional
fraction of patients to $\x$ increases the log determinant.

The trace $\psi(\x,\xi)$ is called the sensitivity at $\x$. Its benchmark is the number $d$ of estimated coefficients. Concavity of the log determinant makes nonpositive derivatives in all directions sufficient as well as necessary. This is the general equivalence theorem for $D$-optimality \citep{kiefer1974,pukelsheim2006}. Thus $\psi(\x,\xi^*)\le d$ throughout $\mathcal X$. Let $\x_i$ be the support points of $\xi$ and let $w_i>0$ be their
allocation weights, with $\sum_i w_i=1$. The weighted average of
the sensitivities is
\[
 \sum_i w_i\psi(\x_i,\xi)
 =\tr\left\{\M(\xi)^{-1}\sum_i w_i\I(\x_i)\right\}
 =\tr\{\M(\xi)^{-1}\M(\xi)\}=d.
\]
For a locally $D$-optimal design $\xi^*$, every sensitivity is at most
$d$. Since their weighted average equals $d$ and each support point
has positive weight, $\psi(\x_i,\xi^*)=d$ at every support point.

To compare a design $\xi$ with a reference design $\xi^*$ having
a nonsingular information matrix, we define its relative
$D$-efficiency as
\[
 \mathrm{eff}_D(\xi\mid\xi^*)
 =\left\{\frac{\det\M(\xi)}{\det\M(\xi^*)}\right\}^{1/d},
\]
where $d$ is the number of parameters. If $\xi^*$ is locally
$D$-optimal on $\mathcal X$, the efficiency of any design on
$\mathcal X$ is at most one.

\FloatBarrier

\section[Numerically computed locally D-optimal designs]{Numerically computed locally $D$-optimal designs}\label{sec:num}

\subsection{One explanatory variable}

\paragraph{Two treatment arms.}Suppose a clinical study can assign a patient to control ($x=0$) or active treatment ($x=1$). The two log-rate regressions have separate intercepts and slopes, so $\f=(1,x)^\T$ and $d=5$.  For illustration, suppose that each endpoint-specific rate is 1
under control ($x=0$) and 2 under treatment ($x=1$). In the
log-linear model \eqref{eq:model}, these planning values correspond
to $\beta_{j0}=0$ and $\beta_{j1}=\log 2$ for $j=1,2$. Hence
\[
 \lambda_1(x)=\lambda_2(x)=\exp(x\log 2)=2^x.
\]
We take the shared rate to be $\lambda_3=0.5$ per time unit. . Without loss of generality  We measure time in units of the planned follow-up duration, so that
the common cutoff for both endpoints is $\tau=1$ \citep[see also][Section~2.3]{buhler2024}.  For example, if time is measured in years, \(\tau=1\) means one year, and the model rates are expressed per year.  The two endpoint
regressions have the same nominal values in this example, but their
coefficients are estimated separately.

Their four regression coefficients are still estimated separately. Direct maximization of the five-dimensional information determinant in R gives $w_0=0.545564$ and $w_1=0.454436$. In a study of 100 patients this suggests approximately 55 on control and 45 on active treatment. The sensitivity equals five at both treatments to within $4\times10^{-11}$. Equal allocation design has $D$-efficiency $99.65\%$. In both treatment groups, rehospitalization and bleeding are equally
likely to occur first because $\lambda_1(x)=\lambda_2(x)$. The shared
rate $\lambda_3$ affects the waiting times but does not affect the
probability of either event order.

\paragraph{Five doses treatment.}
We now extend the two-group design to a setting in which intermediate
doses are available. The SOCRATES-REDUCED heart failure trial assigned
patients to placebo or to one of four target daily doses of vericiguat:
1.25, 2.5, 5, or 10~mg \citep{gheorghiade2015}. Expressing each target
dose as a fraction of 10~mg gives the design region
\[
  \mathcal X=\{0,\;0.125,\;0.25,\;0.5,\;1\},
\]
where $x=0$ denotes placebo. We use these five doses to illustrate the
planning of a study that records time to first rehospitalization and
time to first major bleed. Both endpoints are followed for the same
duration. We use this duration as the unit of time, so that $\tau=1$.

Which of the five doses receive patients when the allocation is chosen
freely? For each set of nominal rates in Table~\ref{tab:five-target-doses},
we maximize the determinant of the information matrix over all
nonnegative dose weights that sum to one. The rates are hypothetical
planning values. The model has five unknown parameters: an intercept
and a slope for each endpoint-specific log rate, and one shared log rate.

\begin{table}[htbp]
\centering
\caption{Locally $D$-optimal allocations on the five-dose region.
The final row gives the $D$-efficiency of assigning $20\%$ to each
dose, relative to the optimal allocation in the same column.}
\label{tab:five-target-doses}
\begin{tabular}{lrr}
\hline
 & Example 1 & Example 2 \\
\hline
Nominal $\lambda_1(x)$ & $e^{-11x}$ & $e^{-4+4.5x}$ \\
Nominal $\lambda_2(x)$ & $e^{-7x}$  & $e^{7-23.5x}$ \\
Nominal $\lambda_3$    & $0.5$      & $e^{2.6}$ \\
\hline
Standardized target dose & \multicolumn{2}{c}{Optimal allocation (\%)} \\
\hline
$0$ (placebo) & 37.35 & 21.99 \\
$0.125$       & 15.51 & 18.11 \\
$0.25$        & 15.11 & 19.65 \\
$0.5$         &  9.44 & 19.55 \\
$1$           & 22.59 & 20.69 \\
\hline
Efficiency of equal allocation (\%) & 93.30 & 99.86 \\
\hline
\end{tabular}
\end{table}

In Example~1, the optimal design assigns patients to every dose even
though no minimum group size was imposed. Placebo receives the largest
share ($37.35\%$), and the half-dose group receives the smallest
($9.44\%$). In Example~2, the optimal allocations range from $18.11\%$
to $21.99\%$. The uniform design with equal allocation is therefore a close alternative in
this example, with $99.86\%$ efficiency.

\begin{figure}[htbp]
\centering
\includegraphics[width=\linewidth]{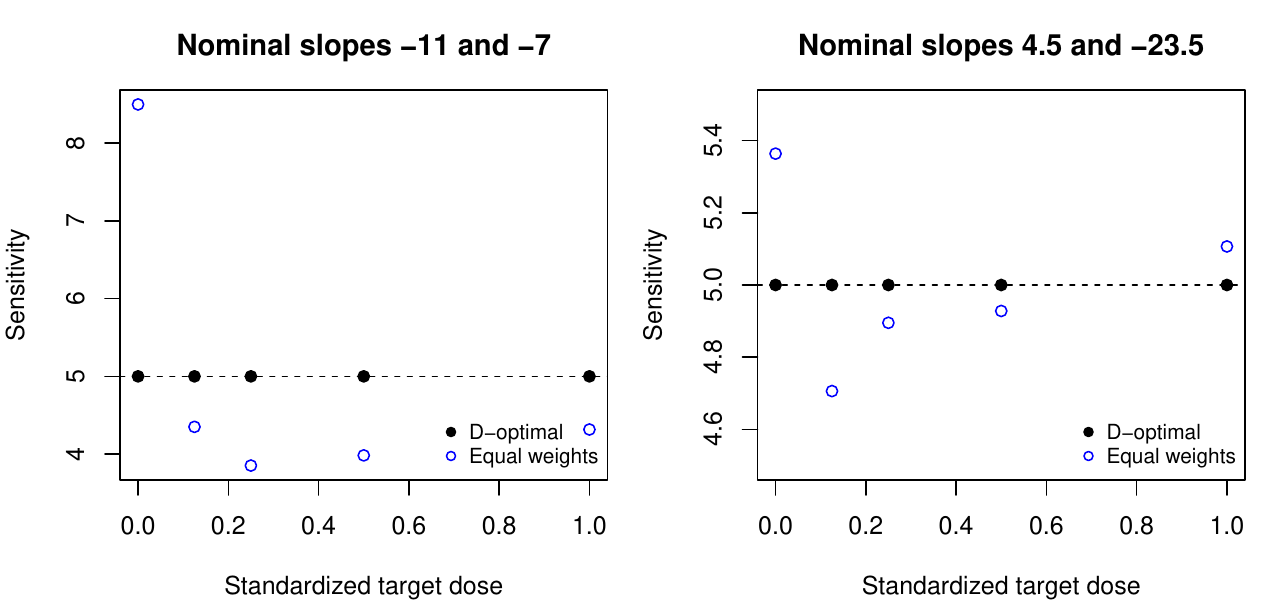}
\caption{Sensitivity at the five available target doses for the
optimal allocation (solid points) and equal allocation (open points).
The horizontal line marks the $D$-optimality bound of five.}
\label{fig:five-target-doses}
\end{figure}

We checked optimality using \eqref{eq:get}. Since all five doses have
positive weight, the sensitivity must equal the number of model
parameters, five, at each dose. Both computed designs satisfy this
condition to within $2\times10^{-10}$ using the unrounded weights
(Figure~\ref{fig:five-target-doses}). For the inform design with equal allocation, the
sensitivity at placebo is $8.499$ in Example~1 and $5.364$ in
Example~2. Both values exceed five, so assigning a slightly larger
share to placebo while reducing the four active groups proportionally
improves the criterion in each example.

\paragraph{Quantitative factor on $[0,1]$.} 
We next allow the standardized target dose $x$ to vary over $[0,1]$,
using the same nominal rates and common follow-up duration $\tau=1$
as in Table~\ref{tab:five-target-doses}. When the five doses were
prespecified, all five received positive weight in both examples.
Allowing the dose levels themselves to be chosen yields designs with
fewer treatment groups.

\begin{figure}[htbp]
\centering
\includegraphics[width=\linewidth]{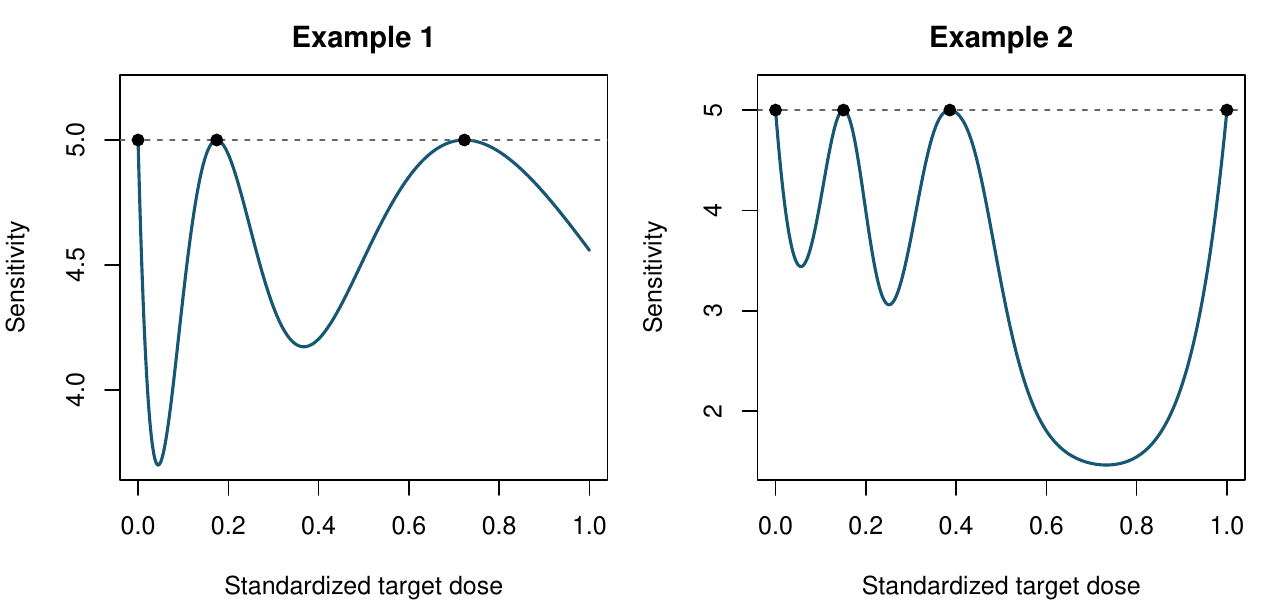}
\caption{Sensitivity of the locally $D$-optimal designs on $[0,1]$
for Examples~1 and~2. The points mark the selected doses, and the
dashed line marks the equivalence bound of five.}
\label{fig:interval-dose-sensitivity}
\end{figure}

In Example~1, the locally $D$-optimal design assigns $37.88\%$ of
patients to placebo, $28.15\%$ to $x=0.17428$, and $33.98\%$ to
$x=0.72313$. In Example~2, the design retains both placebo and the
highest dose. It assigns $23.71\%$, $24.36\%$, $28.48\%$, and
$23.46\%$ of patients to $x=0$, $0.15042$, $0.38605$, and $1$,
respectively. Figure~\ref{fig:interval-dose-sensitivity} gives the
numerical equivalence check. In each example, the sensitivity reaches
five at every selected dose and stays at or below five over the
interval to numerical precision.

The effect of restricting the available doses differs between the
two examples. Relative to the locally $D$-optimal design on $[0,1]$,
the optimal five-dose design has $D$-efficiency $94.90\%$ in
Example~1 and $69.44\%$ in Example~2. In Example~2, assigning $20\%$ of patients to each of the five
prespecified doses has $D$-efficiency $99.86\%$ relative to the
optimal allocation on those same doses. The optimal five-dose design,
in turn, has $D$-efficiency $69.44\%$ relative to the optimal
four-point design on $[0,1]$.

\subsubsection{Two binary treatment factors}
\label{sec:two-binary-treatments}

The AUGUSTUS trial provides a clinical example of a $2\times2$
factorial design \citep{lopes2019}. Patients were randomized to
apixaban ($x_1=1$) or a vitamin~K antagonist ($x_1=0$), and to
aspirin ($x_2=1$) or placebo ($x_2=0$). The four treatment groups
therefore form the design region $\mathcal X=\{0,1\}^2$.
For a study recording time to first rehospitalization and time to
first major bleed, we ask whether the nearly equal allocation used
in AUGUSTUS can arise as a locally $D$-optimal design.

For each endpoint $j=1,2$, we use a log link with a main effect for
each treatment factor,
\[
  \log\lambda_j(x_1,x_2)
  =\beta_{j0}+\beta_{j1}x_1+\beta_{j2}x_2.
\]
The shared rate $\lambda_3$ is constant across the four groups.
We measure time in units of the common follow-up duration, so that
$\tau=1$. The model has seven unknown parameters: three regression
coefficients for each endpoint and one shared log rate.

We use the AUGUSTUS group sizes as target proportions and select
hypothetical nominal rates that reproduce this allocation. Specifically,
we set $\lambda_3=0.5$ and take
\[
\begin{aligned}
 \log\lambda_1(x_1,x_2)
   &= -\tfrac12\log 2 - 0.00908679\,x_1 + (\log 2)x_2,\\
 \log\lambda_2(x_1,x_2)
   &=  \phantom{-}\tfrac12\log 2 - 0.00908679\,x_1 - (\log 2)x_2.
\end{aligned}
\]
At either level of $x_1$, changing $x_2$ from zero to one exchanges
the two endpoint-specific rates. This symmetry allows the two aspirin
assignments to receive equal weight within each anticoagulant group.
We chose the common coefficient of $x_1$ numerically so that, at the
target allocation, the sensitivity is also equal across the two
anticoagulant groups.

\begin{table}[htbp]
\centering
\caption{Reported AUGUSTUS group sizes and locally $D$-optimal
allocations under the hypothetical nominal rates.}
\label{tab:augustus-factorial}
\begin{tabular}{lrrr}
\hline
Treatment combination & Patients & Observed (\%) & Optimal (\%) \\
\hline
Vitamin K antagonist + placebo & 1,154 & 25.01084 & 25.01084 \\
Vitamin K antagonist + aspirin & 1,154 & 25.01084 & 25.01084 \\
Apixaban + placebo             & 1,153 & 24.98916 & 24.98916 \\
Apixaban + aspirin             & 1,153 & 24.98916 & 24.98916 \\
\hline
\end{tabular}
\end{table}

\begin{figure}[htbp]
\centering
\includegraphics[width=0.65\linewidth]{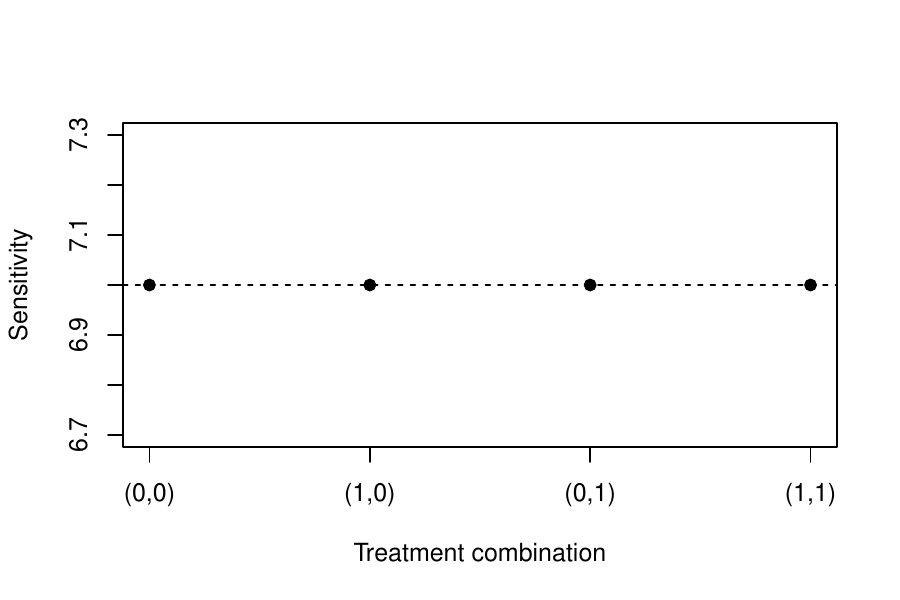}
\caption{Sensitivity at the four treatment combinations for the
allocation in Table~\ref{tab:augustus-factorial}. The dashed line
marks the $D$-optimality bound of seven.}
\label{fig:augustus-factorial}
\end{figure}

Maximizing the determinant of the information matrix over all four
allocation weights reproduces the observed proportions
(Table~\ref{tab:augustus-factorial}). With the unrounded nominal
coefficient, the sensitivity equals seven at each of the four
treatment combinations to numerical precision
(Figure~\ref{fig:augustus-factorial}). Since these four points
constitute the entire design region, the equivalence theorem verifies
local $D$-optimality. Relative to this optimum, assigning exactly
$25\%$ of patients to each group has $D$-efficiency $99.999995\%$.
Thus, under these planning values, the one-patient differences between
groups have a negligible effect on joint estimation.

\paragraph{Quantitative factors on $[0,1]^2$.} We next allow $(x_1,x_2)$ to vary over $[0,1]^2$ under the same
nominal rates and follow-up duration. The numerical equivalence check
gives a maximum sensitivity of seven, attained at each of the four
corners  $(0,0), (1,0), (0,1), (1,1)$  . Thus, the allocation in Table~\ref{tab:augustus-factorial}
remains locally $D$-optimal on the unit square to numerical precision.
Relative to this square optimum, assigning $25\%$ of patients to
each corner has $D$-efficiency $99.999995\%$.

\section{Analytical explanation}\label{sec:theory}

\subsection{Information of the shared rate $\beta_3=\log \lambda_3$}

The intensity matrix proved in Lemma \ref{lem:intensity} can be represented according
to the two endpoint-specific log-rates $\log \lambda_1$ and $\log \lambda_2$ and the shared log-rate
$\log\lambda_3$ in partitioned form at a fixed treatment setting $x$
\begin{equation}\label{eq:s}
 \K=
 \begin{pmatrix}
  \A & \bb\\
  \bb^\T & c
 \end{pmatrix},
 \qquad
 \A=\begin{pmatrix}q_{11}&q_{12}\\q_{12}&q_{22}\end{pmatrix},
 \qquad
 \bb=\begin{pmatrix}q_{13}\\q_{23}\end{pmatrix},
 \qquad c=q_{33}.
\end{equation}
At a treatment setting $\x$, the entry $q_{33}(\x)$ is the Fisher
information for $\beta_3$ when the two endpoint-specific rates are
known. When these rates are also estimated, the efficient Fisher
information for $\beta_3$ is
\[
 i_3(\x)=q_{33}(\x)-\bb(\x)^\T\A(\x)^{-1}\bb(\x).
\]
In this block notation, \(\det\A=q_{11}q_{22}-q_{12}^2\) and the determinant can be written as
\[
\det\K=\det\A\, i_3=(q_{11}q_{22}-q_{12}^2) i_3.
\]
Expanding along the last row gives:
\begin{align*}
\det\K
&= q_{13}(q_{12}q_{23}-q_{13}q_{22})
 - q_{23}(q_{11}q_{23}-q_{12}q_{13})
 + q_{33}(q_{11}q_{22}-q_{12}^2)\\
&= q_{11}q_{22}q_{33}+2q_{12}q_{13}q_{23}
 - q_{11}q_{23}^2-q_{22}q_{13}^2-q_{33}q_{12}^2.
\end{align*}
  
This calculation applies at every treatment setting $\x\in\mathcal X$,
including the case $\mathcal X=[0,1]^k$ with $k\ge 2$, because at
each setting the two endpoint-specific log-rates and the shared
log-rate determine the $3\times3$ intensity matrix $\K(\x)$.

\subsection{Optimal allocation between two treatment levels}
Suppose that a trial compares treatment levels $a<b$. The design
$\xi_w$ assigns a proportion $w$ of the patients to $b$ and $1-w$
to $a$, with $0<w<1$. Write $\A_a=\A(a)$, $\A_b=\A(b)$ and similarly
for $\bb$. For each endpoint, the log-rates at $a$ and $b$ determine
the intercept and slope. Order the four log-rates by treatment group,
followed by $\beta_3$. In these coordinates the information is
\[
 \widetilde{\M}(\xi_w)=
 \begin{pmatrix}
  (1-w)\A_a & \mathbf0 & (1-w)\bb_a\\
  \mathbf0 & w\A_b & w\bb_b\\
  (1-w)\bb_a^\T & w\bb_b^\T & (1-w)q_{33}(a)+wq_{33}(b)
 \end{pmatrix}.
\]
Each patient receives one treatment. This explains the zero blocks.
Both groups contribute information about $\beta_3$. Eliminating the
first two diagonal blocks gives the efficient information
\[
\begin{aligned}
 i_3(\xi_w)
 &=(1-w)\{q_{33}(a)-\bb_a^\T\A_a^{-1}\bb_a\}\\
 &\quad+w\{q_{33}(b)-\bb_b^\T\A_b^{-1}\bb_b\}\\
 &=(1-w)i_3(a)+w i_3(b).
\end{aligned}
\]
For each endpoint the transformation from intercept and slope to the
log-rates at $a,b$ has determinant
$\det\left(\begin{smallmatrix}1&a\\1&b\end{smallmatrix}\right)=b-a$.
The two transformations together have absolute determinant $(b-a)^2$.
Writing $\mathbf J$ for the derivative of the group coordinates with
respect to the regression coefficients gives
$\M=\mathbf J^\T\widetilde{\M}\mathbf J$.
Consequently
\begin{equation}\label{eq:binarydet}
 \det\M(\xi_w,\B\beta)
 =(b-a)^4\det\A_a\det\A_b\,(1-w)^2 w^2\,i_3(\xi_w).
\end{equation}
Only $(1-w)^2w^2$ and $i_3(\xi_w)$ depend on the allocation.
The first factor is largest at equal allocation. The second increases
as more patients are assigned to the group with larger $i_3$.

Only the last two factors  $(1-w)^2w^2$ and $i_3(\xi_w)$ depend on the allocation. The factor
$(1-w)^2w^2$ is largest at equal allocation, i.e., $w=1/2$. The
weighted average $(1-w)i_3(a)+w i_3(b)$ increases as more patients
are assigned to the group that provides greater information about
$\beta_3$. 

\begin{proposition} \label{prop:binary}
On the design region $\{a,b\}$, the unique locally $D$-optimal
proportion assigned to level $b$ is
\begin{equation}\label{eq:weight}
 w^*=\frac12+\frac{r}{4+\sqrt{16+20r^2}},
 \qquad
 r=\frac{i_3(b)-i_3(a)}{i_3(b)+i_3(a)}.
\end{equation}
\begin{itemize}
\item Equal allocation is optimal exactly when $i_3(a)=i_3(b)$.
Otherwise, the group providing greater information about $\beta_3$
receives the larger allocation. 
\item Each group receives strictly between
$40\%$ and $60\%$ of the patients.
\end{itemize}
\end{proposition}

\begin{proof} See Appendix~\ref{Proof_prop:binary}
\end{proof}

\begin{figure}[htbp]
 \centering
 \includegraphics[width=0.85\linewidth]{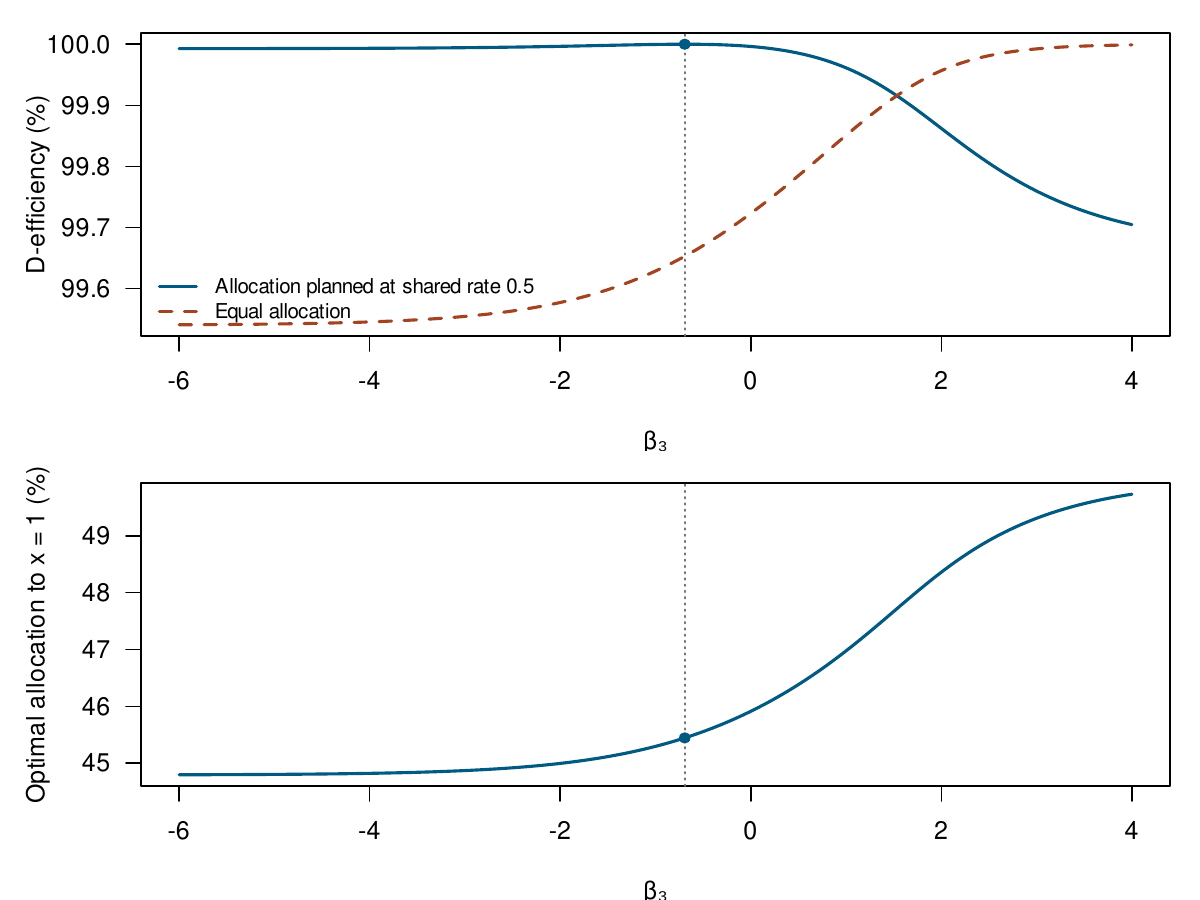}
 \caption{Effect of the shared log-rate on allocation in the
 doubling-rates example. The upper panel compares two fixed designs:
 $45.44\%$ assigned to $x=1$ (solid line) and $50\%$ assigned to
 $x=1$ (dashed line). At each $\beta_3$, the reference for
 $D$-efficiency is the locally optimal binary design at that value.
 The lower panel shows its optimal allocation to $x=1$. The vertical
 dotted line marks $\beta_3=\log(0.5)$, the value used to choose the
 $45.44\%$ allocation.}
 \label{fig:beta3-efficiency}
\end{figure}

\begin{example}\label{ex:binary-doubling}
Take $a=0$, $b=1$, $\tau=1$, $\lambda_1(x)=\lambda_2(x)=2^x$, i.e., $\beta_{10}=\beta_{20}=0, \beta_{11}=\beta_{21}=\log 2$ and $\beta_3=\log(0.5)=-\log 2$. Then
\[
 i_3(0)=0.010999,\qquad i_3(1)=0.004938.
\]
Equation~\eqref{eq:weight} therefore assigns $54.56\%$ of patients
to $x=0$ and $45.44\%$ to $x=1$. Figure~\ref{fig:beta3-efficiency} shows that the locally optimal
proportion assigned to $x=1$ increased from $44.79\%$ to $49.73\%$
over the values examined. Keeping the allocation chosen at
$\lambda_3=0.5$, with $45.44\%$ of patients assigned to $x=1$,
retained at least $99.70\%$ $D$-efficiency relative to the binary
design optimized at each value of $\beta_3$.

\end{example}

\subsection{Optimal allocation on a finite dose region}
\label{sec:finite-dose-allocation}

Suppose a trial can assign patients to $m$ distinct dose levels
$\mathcal X=\{x_1,\ldots,x_m\}$. Let $w_i$ be the proportion assigned
to $x_i$, with $w_i\geq 0$ and $\sum_{i=1}^m w_i=1$.
Write $\xi$ for the design with these weights. For each endpoint, the
log-rate is linear in dose. The model therefore retains four endpoint
regression coefficients and the shared log-rate $\beta_3=\log\lambda_3$,
regardless of how many doses are available.

Let $\mathbf f_i=(1,x_i)^\T$ and define
\[
 \mathbf F_i=
 \begin{pmatrix}
  \mathbf f_i^\T & \mathbf 0^\T\\
  \mathbf 0^\T & \mathbf f_i^\T
 \end{pmatrix},
\]
where each zero vector has two entries. Using the blocks of $\K(x_i)$, the information contributed by one
patient at dose $x_i$ is
\[
 \mathbf I(x_i)=
 \begin{pmatrix}
  \mathbf F_i^\T\A(x_i)\mathbf F_i & \mathbf F_i^\T\bb(x_i)\\
  \bb(x_i)^\T\mathbf F_i & q_{33}(x_i)
 \end{pmatrix}.
\]
The information matrix for
the design is
\[
 \M(\xi,\B{\beta})=\sum_{i=1}^m w_i\mathbf I(x_i)
 =\begin{pmatrix}
   \mathbf M_A & \mathbf m\\
   \mathbf m^\T & M_{33}
  \end{pmatrix},
\]
where
\[
 \mathbf M_A=\sum_{i=1}^m w_i\mathbf F_i^\T\A(x_i)\mathbf F_i,
 \qquad
 \mathbf m=\sum_{i=1}^m w_i\mathbf F_i^\T\bb(x_i),
 \qquad
 M_{33}=\sum_{i=1}^m w_iq_{33}(x_i).
\]
For a design with nonsingular information, eliminating the first
four rows from the last row gives
\begin{equation}\label{eq:finite-dose-det}
 \det\M(\xi,\B{\beta})=\det\mathbf M_A\,i_3(\xi),
 \qquad
 i_3(\xi)=M_{33}-\mathbf m^\T\mathbf M_A^{-1}\mathbf m.
\end{equation}
Here $\det\mathbf M_A$ measures joint information about the four
endpoint coefficients if the shared rate is known. The factor
$i_3(\xi)$ measures the information about the shared log-rate when
those four coefficients must also be estimated.

A design $\xi^*$ with nonsingular information is locally $D$-optimal
on $\mathcal X$ if and only if
\[
 \psi(x_i,\xi^*)=
 \operatorname{tr}\{\M(\xi^*,\B{\beta})^{-1}\mathbf I(x_i)\}
 \leq 5,\qquad i=1,\ldots,m.
\]
Equality holds at every dose with positive weight. In particular,
equal allocation is optimal exactly when its sensitivity equals
five at every available dose.

\begin{proposition}
\label{prop:finite-dose-weights}
Fix the nominal parameter values and let $\mathbf I(x_i)$ denote
the information matrix at dose $x_i$. Suppose a
locally $D$-optimal design assigns positive weight to all $m$
available doses. Set $w_m=1-\sum_{i=1}^{m-1}w_i$ and define
\[
 P(w_1,\ldots,w_{m-1})
 =\det\M(\xi,\B{\beta})=\det\left[
 \mathbf I(x_m)+\sum_{i=1}^{m-1}
 w_i\{\mathbf I(x_i)-\mathbf I(x_m)\}
 \right].
\]
The optimal weights satisfy
\begin{equation}\label{eq:finite-dose-weights}
 \frac{\partial P}{\partial w_i}=0,
 \qquad i=1,\ldots,m-1.
\end{equation}
\end{proposition}

\begin{proof}
See Appendix~\ref{Proof_prop:finite-dose-weights}.
\end{proof}

\begin{example}
Consider $\mathcal X=\{0,\;0.125,\;0.25,\;0.5,\;1\}$, with $x=0$
representing placebo. Under the two sets of nominal rates in
Table~\ref{tab:five-target-doses}, the optimal allocation gives
positive weight to every dose. Hence the sensitivity must equal
five at all five doses, as shown in Figure~\ref{fig:five-target-doses}.
\end{example}

\paragraph{Saturated designs for the one-factor model.}
A saturated design for the one-factor model is supported on two
distinct doses. For example, on the design region
$\mathcal X=\{0,0.125,0.25,0.5,1\}$, a saturated design may
include either placebo and one active dose or two active doses.
There are $\binom{5}{2}=10$ possible pairs. Proposition~\ref{prop:binary}
can be extended to determine the optimal pair and its allocation.

\begin{proposition} 
\label{prop:saturated-dose}
Let $\mathcal X$ be a finite dose region containing at least
two distinct levels. For each pair $a,b\in\mathcal X$, with
$a<b$, let $\xi^*_{ab}$ assign proportion $1-w^*_{ab}$ to $a$
and $w^*_{ab}$ to $b$, where
\begin{equation}\label{eq:saturated-dose-weight}
 w^*_{ab}
 =\frac12+\frac{r_{ab}}{4+\sqrt{16+20r_{ab}^2}},
 \qquad
 r_{ab}=\frac{i_3(b)-i_3(a)}{i_3(b)+i_3(a)}.
\end{equation}
By the general equivalence theorem, the saturated design
$\xi^*_{ab}$ is locally $D$-optimal among all approximate
designs on $\mathcal X$ if and only if
 \begin{equation}\label{eq:saturated-condition}
 \tr\{\M^{-1}(\xi^*_{ab},\B{\beta})\I(x)\}
 \leq 5,
 \qquad x\in\mathcal X\setminus\{a,b\}.
\end{equation}

\end{proposition}

\begin{remark} For any fixed pair $x<y$, Proposition~\ref{prop:binary}
gives the unique optimal allocation. Hence, for any design $\xi$ supported on $\{x,y\}$,
\[
 \det\M(\xi,\B{\beta})
 \leq \det\M(\xi^*_{xy},\B{\beta})
 =D(x,y).
\]
 Denote $ i_3(\xi^*_{ab})
 =(1-w^*_{ab})i_3(a)+w^*_{ab}i_3(b)$ and 
\begin{equation}\label{eq:saturated-dose-det}
 D(a,b)=(b-a)^4\det\A(a)\det\A(b)
 \{w^*_{ab}(1-w^*_{ab})\}^2
 i_3(\xi^*_{ab}),
\end{equation}
 Then  $\xi^*_{ab}$ is locally $D$-optimal among all saturated
designs on $\mathcal X$ if and only if

\begin{equation}\label{eq:saturated-condition}
 \frac{D(x,y)}{D(a,b)}\leq 1
 \qquad\text{for all }x,y\in\mathcal X,\quad x<y.
\end{equation}

Conversely, if $\xi^*_{ab}$ is locally $D$-optimal among
all saturated designs, then
\[
 \det\M(\xi^*_{xy},\B{\beta})
 \leq \det\M(\xi^*_{ab},\B{\beta})
\]
for every pair $x<y$, which establishes
\eqref{eq:saturated-condition}.
\end{remark}

\begin{example}\label{ex:five-extreme}
Consider the five-dose region $\mathcal X=\{0,0.125,0.25,0.5,1\}$ and the nominal values
$ \beta_{10}=\beta_{20}=0, \beta_{11}=\beta_{21}=\log 2, \beta_3=-\log 2, \tau=1$. Thus $\lambda_1(x)=\lambda_2(x)=2^x$ and $\lambda_3=0.5$.
By Proposition~\ref{prop:binary}, the optimal allocation
between placebo and the highest dose is
\[
 \xi^*_{01}=
 \begin{pmatrix}
 0&1\\
 0.545564&0.454436
 \end{pmatrix}.
\]
It remains to examine whether including any of the three
intermediate doses improves the design. Evaluating the
sensitivity function gives $\psi(0.125,\xi^*_{01})\approx 4.24$, $\psi(0.25,\xi^*_{01})\approx 3.64$, $\psi(0.5,\xi^*_{01})\approx 3.01$. 
Since all three values are below five,
Proposition~\ref{prop:saturated-dose} establishes that
$\xi^*_{01}$ is locally $D$-optimal on the entire
five-dose region.

Under these nominal values, allocating patients to placebo
and the highest dose provides the greatest joint precision
for estimating the five model parameters. Including an
intermediate dose would decrease the $D$-criterion.
\end{example}

\begin{figure}[htbp]
 \centering
 \includegraphics[width=\linewidth]{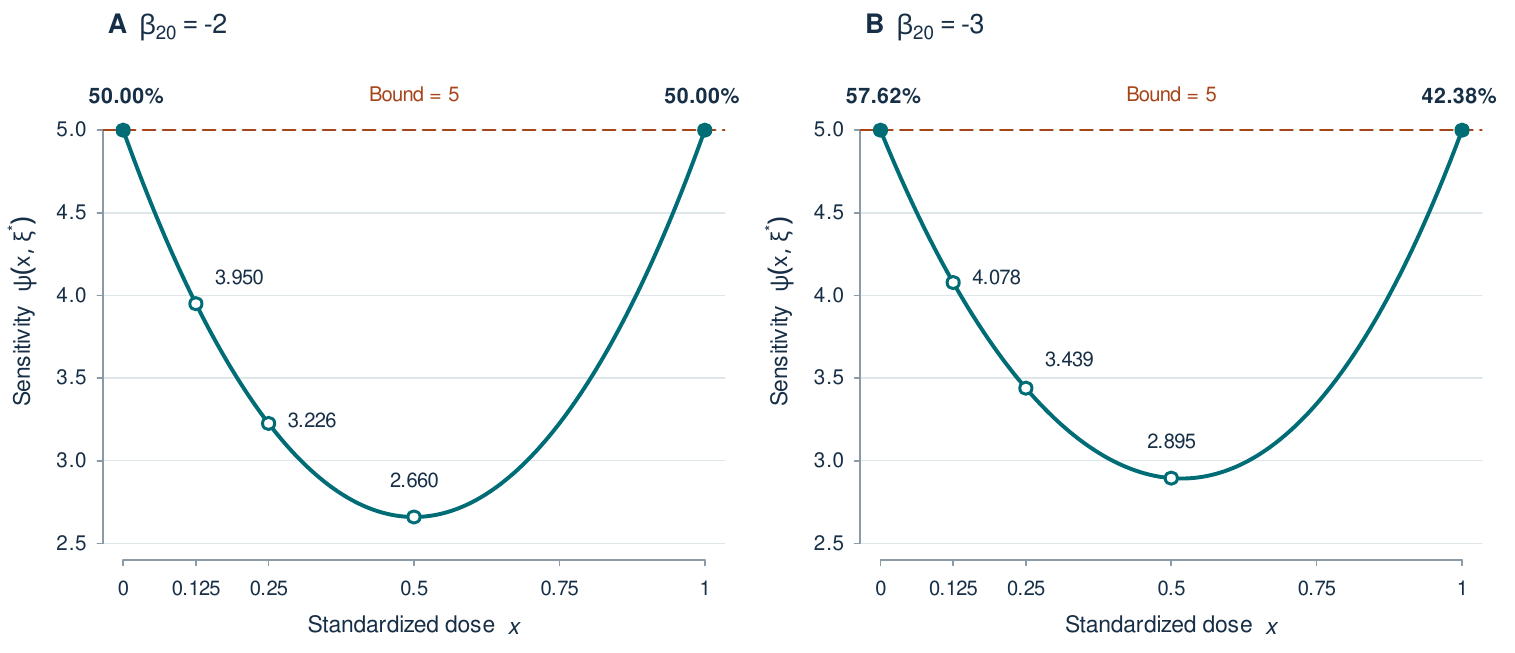}
 \caption{Sensitivity of the two-dose designs when $\beta_{20}=-2$
 (A) and $\beta_{20}=-3$ (B). Filled circles show the two selected
 doses, with their allocation percentages above them. Open circles
 show the sensitivities at the three other study doses.
 The dashed line marks the equivalence bound of five.}
 \label{fig:nonzero-sensitivity}
\end{figure}

\begin{example}
Suppose the study allows placebo and four active doses, with
$\mathcal X=\{0,0.125,0.25,0.5,1\}$. Take $\tau=1$ and consider
the hypothetical planning values
\[
 \log\lambda_1(x)=-1-x,\qquad
 \log\lambda_2(x)=\beta_{20}+x,\qquad
 \beta_3=-2.
\]
The two endpoint-specific rates change in opposite directions as
the dose increases. We vary only the intercept of the second log-rate.

When $\beta_{20}=-2$, the two extreme doses provide the same
efficient information about $\beta_3$,
$i_3(0)=i_3(1)\approx 0.005793$.
Equation~\eqref{eq:saturated-dose-weight} therefore assigns half the
patients to placebo and half to the highest dose.
When $\beta_{20}=-3$, we obtain
$i_3(0)\approx 0.013949$ and $i_3(1)\approx 0.002561$.
The corresponding allocation is $57.62\%$ to placebo and
$42.38\%$ to the highest dose.

Figure~\ref{fig:nonzero-sensitivity} shows that the largest sensitivity
among the three intermediate doses is $3.950$ in the first case
and $4.078$ in the second. Both values are below five.
By Proposition~\ref{prop:saturated-dose}, each two-dose design is
locally $D$-optimal on the five-dose region at its own nominal values.

We also verified by interval arithmetic that the second derivative
of each sensitivity curve is positive throughout $[0,1]$.
Each curve is therefore strictly convex. Since its value is five
at both endpoints, for $0<x<1$ we have
\[
 \psi(x,\xi^*)<
 (1-x)\psi(0,\xi^*)+x\psi(1,\xi^*)=5.
\]
Thus each allocation remains locally $D$-optimal on the entire
interval and on every finite subset containing both $0$ and $1$.
\end{example}

\subsection{Optimal patient allocation on a fixed saturated support}
\label{sec:fixed}
We now generalize the allocation results obtained for two
treatment levels to regression models with an arbitrary
number of factors. In particular, we derive the locally
$D$-optimal allocation on a fixed saturated support,
establish bounds on the optimal weights and characterize
the conditions under which equal allocation is optimal.
We further obtain a sharp lower bound on the $D$-efficiency
of equal allocation that is independent of the nominal
parameter values.

Consider $m$ distinct treatment settings
$\x_1,\ldots,\x_m$, with corresponding allocation proportions
$w_1,\ldots,w_m$, where $w_i>0$ and $\sum_{i=1}^m w_i=1$.
Suppose that $m=p$, where $p$ denotes the number of regression
coefficients for each endpoint, and that the regression vectors
$\f(\x_1),\ldots,\f(\x_m)$ are linearly independent. For example, consider two treatments and  the main-effects model, $\f(\x)=(1,x_1,x_2)^\T$. A saturated design may consist of three groups receiving placebo $(0,0)$, treatment A alone $(1,0)$ and treatment B alone $(0,1)$. 
Let the design matrix 
\[
 \mathbf F=
 \begin{pmatrix}
  \f(\x_1)^\T\\
  \vdots\\
  \f(\x_m)^\T
 \end{pmatrix}.
\]
Since $\mathbf F$ is nonsingular, the 
log-rates at the $m$ treatment settings uniquely determine
the regression coefficients., where Indeed, for $j=1,2$,
\[
 \mathbf F\B{\beta}_j
=
 \begin{pmatrix}
  \log\lambda_j(\x_1)\\
  \vdots\\
  \log\lambda_j(\x_m)
 \end{pmatrix}
\]
Denote $\A_i=\A(\x_i)$ and $\bb_i=\bb(\x_i)$, the information matrix is
\[
 \widetilde{\M}(\xi)=
 \begin{pmatrix}
  w_1\A_1 & \mathbf0 & \cdots & \mathbf0 & w_1\bb_1\\
  \mathbf0 & w_2\A_2 & \cdots & \mathbf0 & w_2\bb_2\\
  \vdots & \vdots & \ddots & \vdots & \vdots\\
  \mathbf0 & \mathbf0 & \cdots & w_m\A_m & w_m\bb_m\\
  w_1\bb_1^\T & w_2\bb_2^\T & \cdots & w_m\bb_m^\T &
  \displaystyle\sum_{i=1}^m w_iq_{33}(\x_i)
 \end{pmatrix}.
\]
The efficient information for $\beta_3$ is
\begin{align*}
 i_3(\xi)
 &=\sum_{i=1}^m w_iq_{33}(\x_i)
   -\sum_{i=1}^m
   (w_i\bb_i)^\T(w_i\A_i)^{-1}(w_i\bb_i)\\
 &=\sum_{i=1}^m w_i
   \bigl\{q_{33}(\x_i)-\bb_i^\T\A_i^{-1}\bb_i\bigr\}\\
 &=\sum_{i=1}^m w_i i_3(\x_i).
\end{align*}
Thus, on a saturated support, the efficient information for
the shared log-rate is the weighted average of the efficient
information provided by the individual treatment groups.

Since each $\A_i$ is a $2\times2$ matrix, we have
$\det(w_i\A_i)=w_i^2\det\A_i$ and thus
\[
 \det\widetilde{\M}(\xi)
 =\left(\prod_{i=1}^m w_i^2\det\A_i\right)i_3(\xi).
\]
The transformation from the regression coefficients to the
endpoint-specific log-rates has absolute determinant
$|\det\mathbf F|^2$. Returning to the original regression
parameters therefore gives
\begin{equation}\label{eq:detM}
 \det\M(\xi,\B{\beta})
 =(\det\mathbf F)^4
  \left(\prod_{i=1}^m\det\A_i\right)
  \left(\prod_{i=1}^m w_i^2\right)i_3(\xi).
\end{equation}

For fixed treatment settings and nominal parameter values,
only the last two factors in \eqref{eq:detM} depend on the
allocation. The product $\prod_{i=1}^m w_i^2$ is maximized
by equal allocation.  

\begin{theorem}
\label{thm:alloc}
On a fixed saturated support of $m$ treatment settings,
the unique locally $D$-optimal allocation is given by
\begin{equation}\label{eq:root}
 w_i^*=\frac{2}{2m+1-\nu i_3(\x_i)},
 \qquad i=1,\ldots,m,
\end{equation}
where $\nu$ is the unique solution of
\[
 \sum_{i=1}^m
 \frac{2}{2m+1-\nu i_3(\x_i)}=1,
 \qquad
 0<\nu<\frac{2m+1}{\max_i i_3(\x_i)}.
\]
Furthermore,
\begin{itemize}
 \item Each treatment group receives a proportion satisfying
 \[
  \frac{2}{2m+1}<w_i^*<\frac{3}{2m+1}.
 \]
 \item A treatment group receives more than $1/m$ of the
 patients if and only if $i_3(\x_i)>i_3(\xi^*)$.
 \item Equal allocation is optimal if and only if
 \[
  i_3(\x_1)=\cdots=i_3(\x_m).
 \]
\end{itemize}
\end{theorem}
\begin{proof}
See Appendix~\ref{Proof_thm:alloc}.
\end{proof}

In clinical trials, equal allocation may be preferred for
practical reasons. It is therefore useful to determine how
much efficiency can be lost when patients are allocated
equally among the selected treatment groups.

\begin{corollary}
\label{cor:effbound}
Let $\bar\xi$ denote the equally weighted design on a fixed
saturated support of $m$ treatment settings, and let $\xi^*$
denote the locally $D$-optimal design on the same support.
Then
\begin{equation}\label{eq:effbound}
 \mathrm{eff}_D(\bar\xi\mid\xi^*)>
 \frac{2m+1}{m}
 \left(\frac{1}{27\,4^{m-1}}\right)^{1/(2m+1)}.
\end{equation}
The lower bound is independent of the nominal parameter values.
\end{corollary}
 \begin{proof}
See Appendix~\ref{Proof_cor:effbound}.
 \end{proof}

\begin{example}
For a trial comparing two treatment groups, $m=2$, and
\eqref{eq:effbound} reduces to
\[
 \mathrm{eff}_D(\bar\xi\mid\xi^*)>
 \left(\frac{3125}{3456}\right)^{1/5}
 \approx 0.980066.
\]
Thus equal randomization retains more than $98\%$ of the
$D$-efficiency of the optimal allocation, irrespective of
the nominal parameter values. 
\end{example}

\section{Conclusion}\label{ord:model}

\subsection{Further work} 

How would the design change if the analysis were restricted to patients
whose first major bleed precedes their first rehospitalization for heart
failure? Following \citet{ordIdais}, we condition the model on
$T_2<T_1$, dividing \eqref{eq:density} by
$\pi_2=\Pr(T_2<T_1)$ gives
\begin{equation}\label{ord:density}
 f_{2<1}(t_1,t_2)=
 \lambda e^{-\lambda t_2}\,
 \lambda_{13}e^{-\lambda_{13}(t_1-t_2)},\qquad 0<t_2<t_1 .
\end{equation}
Thus $T_2$ and $T_1-T_2$ are conditionally independent exponential
waiting times with rates $\lambda=\lambda_2+\lambda_{13}$ and
$\lambda_{13}=\lambda_1+\lambda_3$, respectively.

We compare locally $D$-optimal designs under both analyses
at the same nominal rates and common cutoff $\tau=1$. The conditional
allocations assume that the eventual order is known even for patients
with both times censored at $\tau$.

\paragraph{Two treatment arms.}
Under the nominal parameter values  $\lambda_1(x)=\lambda_2(x)=2^x$ and $\lambda_3=0.5$, of
Example~\ref{ex:binary-doubling}, the full model assigns
$54.56\%$ and $45.44\%$ to the two arms, respectively.
Conditioning on $T_2<T_1$ reduces the rank of the
information matrix from five to four. For the two
estimable waiting-time rates $\lambda$ and $\lambda_{13}$
in each arm, equal allocation is locally $D$-optimal.

\paragraph{Five candidate doses.}
Under the nominal parameter values of
Example~\ref{ex:five-extreme}, the locally $D$-optimal
design for the full model is supported on the two extreme
doses $0$ and $1$. Conditioning on $T_2<T_1$ introduces
a third support point at $x=0.5$.
The sensitivities at the two unused doses are $3.765$ and $4.030$,
both below five. Conditioning can also reduce the number of groups.
In Examples~1 and~2 of Table~\ref{tab:five-target-doses}, the full
model uses all five doses, whereas the conditional designs omit $0.5$
and $0.25$, respectively. Evaluated under the conditional model, the
full-model allocations have $D$-efficiencies of $92.66\%$ and $88.19\%$.

\paragraph{Two binary treatment factors.}
Under the nominal parameter values used in
Table~\ref{tab:augustus-factorial}, conditioning on
$T_2<T_1$ breaks the symmetry of the optimal allocation
between aspirin and placebo. In the order
$(0,0),(0,1),(1,0),(1,1)$, the locally $D$-optimal
weights are $(27.59,22.45,27.58,22.38)\%$, respectively.
Both models involve the same seven regression coefficients.
Nevertheless, equal allocation remains highly efficient,
with a $D$-efficiency of $99.50\%$ under the conditional model.

These examples motivate further work on the conditions under which
event order changes the optimal support. A separate design question
arises when only patients observed to bleed first by $\tau$ are
retained, since the probability of inclusion may vary with dose.

\subsection{Discussion}

The joint analysis of two time-to-event endpoints is of
particular interest in clinical trials evaluating both the
efficacy and safety of a treatment. Despite considerable
attention to the statistical analysis of bivariate survival
data, the corresponding optimal design problem has received
relatively little attention. In this paper, we have developed
a methodology for constructing locally $D$-optimal designs
for the Block--Basu bivariate exponential regression model
under type~I censoring.

Our approach is based on the explicit derivation of the
Fisher information matrix, taking into account the possible
event orders and censoring patterns. The representation of
the information matrix allows us to characterize the optimal
allocation of patients on a fixed saturated support and to
establish bounds on the efficiency of equal allocation.
In particular, for two treatment groups, equal allocation
is more than $98\%$ efficient for all admissible parameter
values. This result provides theoretical support for the
common practice of equal randomization in two-arm trials
under the assumed model.

Our numerical investigations further indicate that, in
dose-finding trials, the choice of dose levels may have
a greater impact on the efficiency of a design than the
allocation of patients among the selected doses. The
optimal choice of treatment settings depends on the
underlying event rates and the duration of follow-up.
These factors should therefore be considered at the
planning stage of a trial.

The proposed designs are locally optimal and require
nominal values of the unknown model parameters.
An important extension would be to investigate Bayesian
and standardized maximin designs to account for uncertainty
in these values. Other directions include the construction
of optimal designs for estimating specific treatment effects,
the incorporation of random censoring and the extension
to more flexible bivariate lifetime distributions.

\appendix
\section*{Appendix}
 
\section{Proof of Lemma~\ref{lem:intensity}}
\label{app:intensity}

By \eqref{eq:density}, the likelihood factorizes into
contributions from the first event time, the event order
and the subsequent waiting time. The corresponding scores
are pairwise uncorrelated by the conditional mean-zero
property. For an exponential waiting time $T$ with rate $\alpha$
and censoring time $c$, the Fisher information for
$\log\alpha$ is
\[
 \alpha\,\mathbb E\{\min(T,c)\}
 =\alpha\int_0^c e^{-\alpha t}\,dt
 =1-e^{-\alpha c}.
\]
Hence, for the first event time, the information for
$\log\lambda$ is $Q$, with
\[
 \nabla_{\B\eta}\log\lambda
 =\frac{1}{\lambda}
 (\lambda_1,\lambda_2,\lambda_3)^\T.
\]
For the event order,
\[
 \log\frac{\pi_1}{\pi_2}=\eta_1-\eta_2,
 \qquad
 \nabla_{\B\eta}\log\frac{\pi_1}{\pi_2}
 =(1,-1,0)^\T.
\]
Since the first event is observed with probability $Q$,
the information for the log odds is $Q\pi_1\pi_2$. For $(j,k)=(1,2)$ or $(2,1)$, conditional on endpoint
$j$ occurring first at time $t_j<\tau$, the information
for $\log\lambda_{k3}$ is
$1-e^{-\lambda_{k3}(\tau-t_j)}$.
By \eqref{eq:H}, its unconditional contribution is
\[
 \pi_j\int_0^\tau
 \lambda e^{-\lambda t_j}
 \left\{1-e^{-\lambda_{k3}(\tau-t_j)}\right\}\,dt_j
 =\pi_jH_j.
\]
Moreover,
\[
 \nabla_{\B\eta}\log\lambda_{23}
 =\frac{1}{\lambda_{23}}(0,\lambda_2,\lambda_3)^\T,
 \qquad
 \nabla_{\B\eta}\log\lambda_{13}
 =\frac{1}{\lambda_{13}}(\lambda_1,0,\lambda_3)^\T.
\]
Combining these contributions yields
\begin{align*}
\K
&=\frac{Q}{\lambda^2}
\begin{pmatrix}
 \lambda_1\\ \lambda_2\\ \lambda_3
\end{pmatrix}
\begin{pmatrix}
 \lambda_1 & \lambda_2 & \lambda_3
\end{pmatrix}\\
&\quad+Q\pi_1\pi_2
\begin{pmatrix}
 1\\ -1\\ 0
\end{pmatrix}
\begin{pmatrix}
 1 & -1 & 0
\end{pmatrix}\\
&\quad+\frac{\pi_1H_1}{\lambda_{23}^2}
\begin{pmatrix}
 0\\ \lambda_2\\ \lambda_3
\end{pmatrix}
\begin{pmatrix}
 0 & \lambda_2 & \lambda_3
\end{pmatrix}\\
&\quad+\frac{\pi_2H_2}{\lambda_{13}^2}
\begin{pmatrix}
 \lambda_1\\ 0\\ \lambda_3
\end{pmatrix}
\begin{pmatrix}
 \lambda_1 & 0 & \lambda_3
\end{pmatrix}.
\end{align*}
The entries in \eqref{eq:entries} follow by direct
calculation. Finally, all four coefficients are strictly positive
and
\[
 \det
 \begin{pmatrix}
  \lambda_1 & \lambda_2 & \lambda_3\\
  1 & -1 & 0\\
  0 & \lambda_2 & \lambda_3
 \end{pmatrix}
 =-\lambda_1\lambda_3\ne0.
\]
Thus, the first three vectors span $\mathbb R^3$,
and consequently $\K$ is symmetric and positive definite.
\hfill$\square$

\section{Proof of Proposition~\ref{prop:binary}} \label{Proof_prop:binary}
Taking the logarithm of the determinant gives
\[
 \log\det\M(\xi_w,\boldsymbol\beta)
 = C+2\log(1-w)+2\log w
   +\log\{(1-w)i_3(a)+wi_3(b)\},
\]
where $C=\log\!\left\{(b-a)^4\det\mathbf A_a\,\det\mathbf A_b\right\}
=4\log(b-a)+\log\det\mathbf A_a+\log\det\mathbf A_b$. is constant in $w$. The log-determinant is strictly
concave on $(0,1)$ and tends to $-\infty$ at both ends. Its unique
maximum therefore satisfies
\[
 \frac{2}{w}-\frac{2}{1-w}
 +\frac{i_3(b)-i_3(a)}{(1-w)i_3(a)+wi_3(b)}=0.
\]
Combining the first two fractions and clearing the denominators gives
\begin{align*}
 0={}&2(1-2w)\{(1-w)i_3(a)+wi_3(b)\}\\
     &+w(1-w)\{i_3(b)-i_3(a)\}.
\end{align*}
Expanding and collecting powers of $w$ yields the quadratic equation
\[
 5\{i_3(b)-i_3(a)\}w^2
 +\{7i_3(a)-3i_3(b)\}w-2i_3(a)=0.
\]

If $i_3(a)=i_3(b)$, the equation reduces to $w=1/2$.
Otherwise, write $r=\{i_3(b)-i_3(a)\}/\{i_3(b)+i_3(a)\}$.
Dividing the quadratic by $i_3(a)+i_3(b)$ gives
\[
 5rw^2+(2-5r)w+r-1=0.
\]
By the quadratic formula, the root in $(0,1)$ is
\begin{align*}
 w^*
 &=\frac{5r-2+\sqrt{4+5r^2}}{10r}\\
 &=\frac12+\frac{\sqrt{4+5r^2}-2}{10r}\\
 &=\frac12+\frac{r}{4+\sqrt{16+20r^2}},
\end{align*}
where the last step follows by rationalizing the numerator.
To obtain the allocation bounds, write the first-order condition as
\[
 \frac{2}{w^*}
 +\frac{i_3(b)}{(1-w^*)i_3(a)+w^*i_3(b)}=5.
\]
The second term is positive, so $w^*>2/5$. Exchanging the labels
$a$ and $b$ gives $1-w^*>2/5$, hence $w^*<3/5$.
\hfill$\square$

\section{Proof of Proposition~\ref{prop:finite-dose-weights}}
\label{Proof_prop:finite-dose-weights}

Since $w_m=1-\sum_{i=1}^{m-1}w_i$, differentiation gives
\[
 \frac{\partial\M}{\partial w_i}
 =\mathbf I(x_i)-\mathbf I(x_m),
 \qquad i=1,\ldots,m-1.
\]
By Jacobi's formula for the derivative of a determinant,
\begin{align*}
 \frac{\partial P}{\partial w_i}
 &=P\,\tr\left\{
 \M^{-1}\bigl(\mathbf I(x_i)-\mathbf I(x_m)\bigr)
 \right\}\\
 &=P\{\psi(x_i,\xi)-\psi(x_m,\xi)\}.
\end{align*}
Since all weights are positive, the maximum is attained
at an interior point of the weight simplex. Consequently,
all partial derivatives vanish, which establishes
\eqref{eq:finite-dose-weights}.

Conversely, suppose that $P>0$ and all partial derivatives
vanish. Then
\[
 \psi(x_1,\xi)=\cdots=\psi(x_m,\xi).
\]
Since
\[
 \sum_{i=1}^{m}w_i\psi(x_i,\xi)
 =\tr\{\M^{-1}\M\}=5,
\]
the common sensitivity equals five. Thus, by the general
equivalence theorem, $\xi$ is locally $D$-optimal on
$\mathcal X=\{x_1,\ldots,x_m\}$.
\hfill$\square$

\section{Proof of Theorem~\ref{thm:alloc}}\label{Proof_thm:alloc}

Let $m=p\ge 2$ and restrict the design region to
$\{\x_1,\ldots,\x_m\}$. By \eqref{eq:detM}, the determinant
is positive in the interior of the weight simplex and vanishes
on its boundary. Hence every optimal allocation has positive weights.
Write $\mathbf D=\operatorname{diag}(w_1\A_1,\ldots,w_m\A_m)$, $\bb=(w_1\bb_1^\T,\ldots,w_m\bb_m^\T)^\T$
and $c=\sum_{i=1}^m w_iq_{33}(\x_i)$. The  information matrix is
\[
 \widetilde{\M}(\xi)=
 \begin{pmatrix}
  \mathbf D & \bb\\
  \bb^\T & c
 \end{pmatrix},
\]
The Schur complement of
$\mathbf D$ is
\begin{align*}
 c-\bb^\T\mathbf D^{-1}\bb
 &=\sum_{i=1}^m w_i
   \bigl\{q_{33}(\x_i)-\bb_i^\T\A_i^{-1}\bb_i\bigr\}\\
 &=\sum_{i=1}^m w_i i_3(\x_i)=i_3(\xi)>0.
\end{align*}
The block inverse formula therefore gives
\begin{align*}
 \widetilde{\M}(\xi)^{-1}
 &=
 \begin{pmatrix}
  \mathbf D^{-1}
  +\dfrac{\mathbf D^{-1}\bb\bb^\T\mathbf D^{-1}}{i_3(\xi)}
  & -\dfrac{\mathbf D^{-1}\bb}{i_3(\xi)}\\[8pt]
  -\dfrac{\bb^\T\mathbf D^{-1}}{i_3(\xi)}
  & \dfrac{1}{i_3(\xi)}
 \end{pmatrix}\\[6pt]
 &=
 \begin{pmatrix}
  \mathbf D^{-1}&\mathbf0\\
  \mathbf0^\T&0
 \end{pmatrix}
 +\frac{1}{i_3(\xi)}
 \begin{pmatrix}
  -\mathbf D^{-1}\bb\\1
 \end{pmatrix}
\begin{pmatrix}
  -\bb^\T\mathbf D^{-1}&1
 \end{pmatrix}
\end{align*}
We have
\[
 \mathbf D^{-1}\bb
 =
 \begin{pmatrix}
  (w_1\A_1)^{-1} & & \mathbf0\\
  & \ddots &\\
  \mathbf0 & & (w_m\A_m)^{-1}
 \end{pmatrix}
 \begin{pmatrix}
  w_1\bb_1\\ \vdots\\ w_m\bb_m
 \end{pmatrix}
 =
 \begin{pmatrix}
  \A_1^{-1}\bb_1\\ \vdots\\ \A_m^{-1}\bb_m
 \end{pmatrix}.
\]
Denote  $\mathbf v^\T=
\begin{pmatrix}
  -\bb^\T\mathbf D^{-1}&1
 \end{pmatrix}=
 \bigl(-\bb_1^\T\A_1^{-1},\ldots,-\bb_m^\T\A_m^{-1},1\bigr).
$ and let $\widetilde{\I}(\x_i)$ denote the information at $\x_i$ in
these coordinates.  Hence
\[
 \widetilde{\I}(\x_i)\mathbf v
 =
 \begin{pmatrix}
  \mathbf 0_{2m}\\
  q_{33}(\x_i)-\bb_i^\T\A_i^{-1}\bb_i
 \end{pmatrix}
 =
 \begin{pmatrix}
  \mathbf 0_{2m}\\ i_3(\x_i)
 \end{pmatrix},
\]
since $\A_i(-\A_i^{-1}\bb_i)+\bb_i=\mathbf0$. The last entry
of $\mathbf v$ is one, so
$\mathbf v^\T\widetilde{\I}(\x_i)\mathbf v=i_3(\x_i)$. Then 
\begin{align*}
 \psi(\x_i,\xi)
 &=\tr\{\widetilde{\M}(\xi)^{-1}\widetilde{\I}(\x_i)\}\\
 &=\frac{1}{w_i}\tr(\A_i^{-1}\A_i)
   +\frac{\mathbf v^\T\widetilde{\I}(\x_i)\mathbf v}{i_3(\xi)}\\
 &=\frac{2}{w_i}+\frac{i_3(\x_i)}{i_3(\xi)},
 \qquad i=1,\ldots,m.
\end{align*}

By the general equivalence theorem \citep{kiefer1974,pukelsheim2006},
$\xi^*$ is locally $D$-optimal on the fixed support if and only if
\begin{equation}\label{eq:alloc-get}
 \frac{2}{w_i^*}+\frac{i_3(\x_i)}{i_3(\xi^*)}=2m+1,
 \qquad i=1,\ldots,m.
\end{equation}
Setting $\nu=1/i_3(\xi^*)$ yields \eqref{eq:root}.
The normalization $\sum_i w_i^*=1$ gives
\[
 \sum_{i=1}^m\frac{2}{2m+1-\nu i_3(\x_i)}=1.
\]
Since $i_3(\x_i)>0$ for all $i$, the left-hand side increases
strictly from $2m/(2m+1)$ to infinity as $\nu$ increases from
zero to $(2m+1)/\max_i i_3(\x_i)$. Hence the root is unique.
Conversely, for the weights in \eqref{eq:root}, summing
$(2m+1)w_i^*-\nu w_i^*i_3(\x_i)=2$ over $i$ gives
$\nu i_3(\xi^*)=1$. Thus \eqref{eq:alloc-get} holds, proving
optimality and uniqueness.

Finally, \eqref{eq:alloc-get} implies
\[
 2<(2m+1)w_i^*
 =2+\frac{w_i^*i_3(\x_i)}{\sum_{j=1}^m w_j^*i_3(\x_j)}<3,
\]
where the last inequality follows from $m\ge2$ and the
positivity of all summands. Moreover,
\[
 w_i^*-\frac1m
 =\frac{w_i^*}{2m\,i_3(\xi^*)}
   \bigl\{i_3(\x_i)-i_3(\xi^*)\bigr\}.
\]
This proves the stated comparison with $1/m$ and the
characterization of equal allocation.
\hfill$\square$

\section{Proof of Corollary~\ref{cor:effbound}}\label{Proof_cor:effbound}

Let $m=p\ge2$ and $d=2m+1$. By \eqref{eq:detM},
\begin{align*}
 \mathrm{eff}_D(\bar\xi\mid\xi^*)
 &=\left\{\frac{\det\M(\bar\xi,\B{\beta})}
                {\det\M(\xi^*,\B{\beta})}\right\}^{1/d}\\[3pt]
 &=\left\{\frac{m^{-2m}i_3(\bar\xi)}
         {\bigl\{\prod_{j=1}^m(w_j^*)^2\bigr\}i_3(\xi^*)}
   \right\}^{1/d}\\[3pt]
 &=\frac1m\left\{
   \frac{\displaystyle\sum_{i=1}^m i_3(\x_i)}
        {\displaystyle\sum_{i=1}^m i_3(\x_i)
         (w_i^*)^3\prod_{j\ne i}(w_j^*)^2}
   \right\}^{1/d}.
\end{align*}
For each $i$, apply the arithmetic--geometric mean inequality to
three copies of $w_i^*/3$ and two copies of $w_j^*/2$ for each
$j\ne i$. This gives
\[
 \left\{
  \left(\frac{w_i^*}{3}\right)^3
  \prod_{j\ne i}\left(\frac{w_j^*}{2}\right)^2
 \right\}^{1/d}
 \le \frac{1}{d}\left(w_i^*+\sum_{j\ne i}w_j^*\right)
 =\frac1d.
\]
Equality requires $w_i^*=3/d$ and $w_j^*=2/d$ for all $j\ne i$.
Since $w_i^*<3/d$ by Theorem~\ref{thm:alloc}, we have
\[
 (w_i^*)^3\prod_{j\ne i}(w_j^*)^2
 <\frac{27\,4^{m-1}}{d^d},\qquad i=1,\ldots,m.
\]
Since $i_3(\x_i)>0$ for all $i$, substitution yields
\[
 \mathrm{eff}_D(\bar\xi\mid\xi^*)
 >
 \frac{1}{m}\left\{\frac{d^d}{27\,4^{m-1}}\right\}^{1/d}
 =\frac{d}{m}\left(\frac{1}{27\,4^{m-1}}\right)^{1/d},
\]
which proves \eqref{eq:effbound}.
\hfill$\square$

\small
\setlength{\bibsep}{4pt}

\end{document}